%% file: main.tex
\documentclass[conference]{IEEEtran}
\IEEEoverridecommandlockouts

\usepackage{cite}
\usepackage{booktabs}
\usepackage{amsmath,amssymb,amsfonts}
\usepackage{algorithm}
\usepackage{algorithmicx}
\usepackage{algpseudocode}
\usepackage{graphicx}
\usepackage{textcomp}
\usepackage{xcolor}

\def\BibTeX{{\rm B\kern-.05em{\sc i\kern-.025em b}\kern-.08em
    T\kern-.2em\lower.7ex\hbox{E}\kern-.125emX}}
\newcommand{\method}{PAEO}

\begin{document}

\title{Phase-Aware Orchestration for Generative AI Serving at the Wireless Edge%
\thanks{Corresponding author: Xing Hao.}}

\author{
\IEEEauthorblockN{Ziru Chen\textsuperscript{1},
Faquan Wang\textsuperscript{2},
Xing Hao\textsuperscript{3*}, and
Lin X. Cai\textsuperscript{1}}
\IEEEauthorblockA{\textsuperscript{1}Department of Electrical and Computer Engineering,
Illinois Institute of Technology, Chicago, IL, USA}
\IEEEauthorblockA{\textsuperscript{2}School of Engineering and Applied Science, Columbia University, New York, NY, USA}
\IEEEauthorblockA{\textsuperscript{3}School of Electronic Information,
Northwest University, Xi'an, China}
}

\maketitle

\begin{abstract}
Interactive generative artificial intelligence at the wireless edge must
simultaneously control time to first token (TTFT), time per output token
(TPOT), finite key--value (KV) cache, heterogeneous compute, and user
mobility.  Treating requests as indivisible jobs obscures a central conflict:
long prefills delay active decodes, whereas strict decode priority can starve
new sessions.  We present phase-aware edge orchestration (\method), an online
policy that combines cache-reserved admission, backlog- and cache-aware
placement, deadline-guarded chunked prefill, and feasibility-gated KV-state
migration.  \method{} uses only information available online, including an
estimated output length, and requires linear work in the number of candidate
edge nodes per arrival.  A reproducible discrete-event study compares five
policies over 20 common-random-number seeds.  At the highest tested load,
\method{} raises the fraction of all arrivals completing within both
service-level objectives (SLOs) from
47.6\% under decode-first to 69.9\%, while decode-first retains lower TPOT.
With moderate inter-edge bandwidth and 70\% mobile sessions, \method{} adds
45.7 percentage points of mobile-session success; under constrained backhaul,
the advantage disappears.  Results expose when phase protection, cache
reservation, placement, and migration help, rather than asserting universal
dominance.
\end{abstract}


\section{Introduction}
Large language models (LLMs) increasingly power interactive services whose quality
depends on both a prompt first response and a steady token stream. Multi-access edge
computing (MEC) cuts network delay by placing compute and storage near
users~\cite{mao2017mec,zhang2024mobile}, but also spreads inference across sites
with heterogeneous compute, finite memory, different access delays, and changing user
association~\cite{chen2024optimizing,chen2025hierarchical}. An edge controller must therefore
decide not only where to run a request, but whether to admit it, which inference phase
to serve next, and whether its growing state should follow a handover.

Autoregressive inference couples these decisions. A request runs a prompt-dependent
prefill and then a sequential decode with distinct resource and latency
profiles~\cite{patel2024splitwise,zhong2024distserve}. A long prefill shortens its own
time to first token (TTFT) but blocks active sessions, whereas strict decode priority
protects time per output token (TPOT) yet starves new requests. The key--value (KV)
cache grows with context and stays resident during decode, so optimistic admission
risks runtime exhaustion~\cite{kwon2023vllm}. Mobility adds a choice between remote
continuation and moving an expanding state over finite inter-edge bandwidth.
Optimizing any one decision can thus shift delay or resource pressure elsewhere.

Datacenter serving systems offer key mechanisms: iteration-level scheduling in
Orca~\cite{yu2022orca}, paged KV memory in vLLM~\cite{kwon2023vllm}, chunked prefill in
Sarathi-Serve~\cite{agrawal2024sarathi}, phase splitting in Splitwise and
DistServe~\cite{patel2024splitwise,zhong2024distserve}, and live request migration in
Llumnix~\cite{sun2024llumnix}. These systems assume well-provisioned clusters with fast
interconnects, and do not account for node-specific wireless access, scarce cache, or
bandwidth-limited state transfer at the edge. On the edge side, context-aware container
orchestration and budget-constrained serverless provisioning~\cite{guan2024context,chen2025cost}
treat workloads as stateless functions, while wireless LLM studies address joint model
caching and inference~\cite{zhu2025wireless}, long-context caching and
offloading~\cite{xu2025mobileedge}, and KV transfer for handover~\cite{lee2026handover}.
None of these alone determines when a prefill chunk is safe for active decodes, whether
a cache reservation remains feasible, or whether state transfer beats remote
continuation. What is missing is an online orchestrator that weighs phase urgency,
backlog, memory pressure, access delay, and transfer feasibility under one
service-level objective (SLO).

We fill this gap with phase-aware edge orchestration (PAEO), a lightweight policy above
the inference kernel. PAEO reserves estimated KV demand at admission, places requests by
access, backlog, service, and cache-pressure terms, admits bounded prefill chunks only
when active-decode deadlines stay protected, and migrates state only when transfer and
target conditions justify it. All decisions use online information, including an
estimated output length, and placement is linear in the number of candidate nodes.
Rather than solving an offline schedule that requires future arrivals and output
lengths, or training a learned policy, PAEO relies on inspectable rules whose effect
can be isolated through ablation. Our contributions are threefold:
\begin{itemize}
  \item We formulate edge LLM orchestration with an all-arrival joint service success
  (JSS) metric that charges rejection and interruption, so selective admission cannot
  inflate SLO attainment.
  \item We develop an online policy that coordinates cache-reserved admission, dynamic
  placement, decode-deadline protection, and feasibility-gated migration rather than
  tuning each in isolation.
  \item Over 20 paired seeds across load, cache, heterogeneity, mobility, and backhaul,
  PAEO raises joint success at the highest load from 47.6\% under decode-first to
  69.9\% and adds 45.7 points at 70\% mobility under feasible backhaul, while losing
  its advantage when transfer is constrained. Component ablations further show when
  phase protection, cache reservation, placement, and migration each contribute.
\end{itemize}

\section{System Model and Objective}
\subsection{Edge and Request Model}
Consider edge nodes $j\in\mathcal{N}$.  Node $j$ has normalized compute rate
$g_j$, KV-cache capacity $C_j$, and wireless access delay $d_j$.  Compute at
each node is a single-server abstraction shared by prefill and decode.  This
model intentionally captures scheduling interference, not GPU kernel timing.

Request $r$ arrives at $a_r$ with home association $h_r$, prompt length $p_r$,
realized output length $o_r$, and online estimate $\hat{o}_r$.  The controller
does not observe $o_r$ before completion.  Its prefill work at node $j$ is
\begin{equation}
 s^{\mathrm{P}}_{rj}=\frac{w_{\mathrm{P}}p_r}{g_j},
 \label{eq:prefill}
\end{equation}
and the work for decode token $k$ is
\begin{equation}
 s^{\mathrm{D}}_{rjk}=\frac{w_{\mathrm{D}}[1+\eta(p_r+k)]}{g_j}
 +\delta_{rj},
 \label{eq:decode}
\end{equation}
where $\eta$ models context-dependent decode cost and $\delta_{rj}$ is an
added remote-access penalty after an association change.  Cache consumption
is $q(p_r+k)$ after $k$ generated tokens.

We measure TTFT from arrival to the first completed token and TPOT as the
maximum inter-token interval of a request.  Given limits $L^{\mathrm{F}}$ and
$L^{\mathrm{T}}$, request $r$ succeeds only if it completes and satisfies both
limits.  The primary metric is
\begin{equation}
 \begin{aligned}
 \mathrm{JSS}=\frac{1}{|\mathcal{R}|}\sum_{r\in\mathcal{R}}\mathbf{1}\{&r
 \text{ completes},\ \mathrm{TTFT}_r\le L^{\mathrm{F}},\\[-2pt]
 &\mathrm{TPOT}_r\le L^{\mathrm{T}}\}.
 \end{aligned}
 \label{eq:jss}
\end{equation}
Unlike a metric conditioned on admission, JSS counts rejected and interrupted
arrivals as failures.

\subsection{Mobility}
After a handover from source $i$ to target $j$, a request with $k$ generated
tokens has state size $q(p_r+k)$ and transfer time
$T^{\mathrm{mig}}_{rij}=q(p_r+k)/b_{ij}$, where $b_{ij}$ is available
inter-edge bandwidth.  The state may migrate or decode may continue remotely.
Migration is therefore an online feasibility decision, not a mandatory
reaction to every association change.

\subsection{Online Orchestration Problem}
At an arrival, the controller chooses admission and, if admitted, one feasible
node.  At a service completion it chooses a prefill chunk or decode token; at
a handover it chooses retention or migration.  These decisions are causal:
the controller knows current queues, reservations, associations, generated
tokens, and $\hat{o}_r$, but not future arrivals, handovers, or $o_r$.  They
must satisfy
\begin{equation}
 M_j(t)=\sum_{r:\,j_r(t)=j}m_r(t)\le C_j,\qquad \forall j,t,
 \label{eq:capacity}
\end{equation}
and only one service quantum can occupy a node at a time.  Migration also
consumes transfer time and must install the request's full reservation at the
target.  The objective is to maximize JSS in (\ref{eq:jss}) over the operating
interval.  Since future work and mobility are unknown, an offline integer
schedule is unavailable and is not our goal.  We instead balance three forms
of slack: time before TTFT, time before active decode deadlines, and cache
headroom.  A cache-infeasible arrival is rejected, a later expansion that
cannot fit is interrupted, and an unattractive transfer falls back to remote
service.  All three remain observable outcomes in the primary metric.

\section{Phase-Aware Edge Orchestration}
\subsection{Cache-Reserved Admission and Placement}
At admission, \method{} reserves
\begin{equation}
 m_r^{\mathrm{res}}=q(p_r+\hat{o}_r).
 \label{eq:reserve}
\end{equation}
If the realized output later exceeds the estimate, reservation grows one token
at a time; a request is interrupted rather than exceeding physical capacity.
For each feasible node, the controller predicts the remaining busy time and
queued service as backlog $B_j(t)$.  It selects
\begin{equation}
 \begin{aligned}
 j_r^*=\arg\min_{j\in\mathcal{F}_r(t)}\bigg[&d_j+B_j(t)
 +\frac{w_{\mathrm{P}}p_r}{g_j}\\[-2pt]
 &+\lambda_c\left(\frac{M_j(t)+m_r^{\mathrm{res}}}{C_j}\right)^2\bigg],
 \end{aligned}
 \label{eq:placement}
\end{equation}
where $M_j(t)$ is current reservation and $\mathcal{F}_r(t)$ contains nodes
with sufficient cache.  The squared pressure term discourages packing a node
near exhaustion without imposing a hard utilization target.

\subsection{Deadline-Guarded Phase Service}
Each admitted prefill is split into chunks of at most $K$ tokens.  Let
$D_{\min}(t)$ be the earliest predicted next-token deadline among queued
decodes, and let $s_c$ be the candidate prefill-chunk time.  \method{} starts
the oldest prefill chunk only when
\begin{equation}
 t+s_c\le D_{\min}(t)-\gamma,
 \label{eq:guard}
\end{equation}
where $\gamma$ is a decode guard.  Otherwise it serves the decode with the
earliest deadline.  If only one phase is queued, that phase runs.  This rule
differs from permanent decode priority: safe prefill gaps remain usable, while
active next-token service receives explicit protection.

\subsection{Feasibility-Gated Migration}
On handover, \method{} estimates remaining remote-access cost as
\begin{equation}
 R_r(t)=\max\{1,\hat{o}_r-k\}\delta^{\mathrm{remote}},
\end{equation}
and migration cost as $G_{rj}(t)=T^{\mathrm{mig}}_{rij}+B_j(t)$.  It migrates
only if (i) $T^{\mathrm{mig}}_{rij}\le\Delta_{\mathrm{mig}}$, (ii)
$G_{rj}(t)<R_r(t)$, and (iii) the target cache can hold the reservation.
Otherwise service remains remote when allowed.  An in-flight service quantum
finishes before migration.  Thus slow transfer, high target backlog, or cache
pressure can all correctly make retention preferable.

\begin{algorithm}[h]
\caption{Online operation of \method{}}
\label{alg:paeo}
\footnotesize
\begin{algorithmic}[1]
\Require Node state $(B_j,M_j,C_j,g_j,d_j)$ and request estimate $\hat{o}_r$
\Statex \textbf{On request $r$ arrival:}
  \State Compute $m_r^{\mathrm{res}}$ by (\ref{eq:reserve})
  \State Form cache-feasible set $\mathcal{F}_r(t)$
  \If{$\mathcal{F}_r(t)=\emptyset$} \State reject $r$
  \Else \State place $r$ by (\ref{eq:placement}) and reserve cache \EndIf
\Statex \textbf{When node $j$ becomes idle:}
  \State Find the earliest active decode deadline $D_{\min}(t)$
  \If{oldest prefill chunk satisfies (\ref{eq:guard})}
    \State execute one bounded prefill chunk
  \Else \State execute the earliest-deadline decode token \EndIf
\Statex \textbf{On handover of request $r$ from $i$ to $j$:}
  \State Compute $T^{\mathrm{mig}}_{rij}$, $R_r(t)$, and $G_{rj}(t)$
  \If{deadline, cost, and target-cache tests all pass}
    \State migrate after the current service quantum
  \Else \State retain remote decode with access penalty \EndIf
\end{algorithmic}
\end{algorithm}

\subsection{Online Information and Safety Properties}
Algorithm~\ref{alg:paeo} separates workload truth from controller information.
The trace generator knows $o_r$ to terminate a request, but admission,
placement, and migration use $\hat{o}_r$ and observed generated tokens only.
The controller therefore cannot improve a decision by looking into a future
output.  Three invariants hold after every event: node reservation never
exceeds $C_j$; moving a request releases the source reservation before
installing it at the target; and completion or interruption releases all
remaining reservation.  If an underestimated request needs another decode
token, it expands by $q$ only when capacity is available.  These rules make
rejection and interruption explicit outcomes in (\ref{eq:jss}) rather than
silent drops.

\subsection{Why the Decisions Are Coupled}
The components in Algorithm~\ref{alg:paeo} act at different points in a
request's lifetime but exchange the same resources.  Placement based only on
access delay can send a long prompt to the near but slow node, increasing both
its TTFT and the decode backlog it creates.  Placement based only on compute
can overload the faster node's cache.  Equation~(\ref{eq:placement}) exposes
this trade-off through access, backlog, service, and pressure terms.

Cache admission and phase scheduling are also inseparable.  Reserving state
for future decode is memory-safe but does not create the compute slack needed
to serve it.  Conversely, aggressive prefill creates more active sessions and
imminent next-token deadlines.  The guard in (\ref{eq:guard}) is a local
lookahead test: a candidate chunk runs only when it fits before the earliest
protected decode.  This inspectable rule avoids an unsupported optimality
claim.

Finally, mobility changes wireless and compute state together.  A target with
lower access delay can still be a poor destination when its backlog is long
or cache is full.  Transferring a small early context can help, whereas a
later, larger context may cost more than the remaining remote penalty.
Comparing $G_{rj}(t)$ with $R_r(t)$ binds migration to the same backlog and
cache state used at admission.  These couplings motivate component ablations
rather than treating \method{} as an opaque heuristic.

An arrival evaluates every candidate node once, giving $O(|\mathcal{N}|)$
placement work plus queue/active-decode inspection.  Scheduling and migration
use no global optimization and no learned model.

\section{Evaluation}
\subsection{Methodology}
We implement a transparent discrete-event simulator and release configuration,
per-request logs, per-migration logs, and plotting scripts with the manuscript.
The two nodes are deliberately heterogeneous: $(g_j,C_j,d_j)$ are
$(1.25,4400,0.045)$ and $(0.85,3000,0.015)$.  Short/long prompts contain
120/900 tokens with long-prompt probability 0.30; outputs contain 24/110
tokens with long-output probability 0.35.  The fixed online output estimate is
62 tokens.  We use $w_{\mathrm{P}}=0.0019$, $w_{\mathrm{D}}=0.010$,
$\eta=0.0002$, chunk size $K=24$, $L^{\mathrm{F}}=1.60$, and
$L^{\mathrm{T}}=0.085$.  Remote access adds 0.045 time units.  Unless swept,
handover probability is 0.30, state bandwidth is 3000 tokens/time unit, and
$\Delta_{\mathrm{mig}}=0.45$.

The cache-pressure weight $\lambda_c=48$ was chosen on held-out seeds
101--105 across four high-load/mobility settings; all reported results use
seeds 1--20.  Each point reports a mean and normal-approximation 95\%
confidence interval.  For a given seed, all policies receive the same Poisson
arrivals, prompt/output lengths, associations, and mobility events.

We compare \method{} with: (i) dynamic placement plus phase-agnostic
First-Come-First-Served (FCFS), (ii) prefill-first, (iii) decode-first, and
(iv) static home-node placement plus FCFS.  These are controlled policy baselines, not reimplementations of the
cited production systems.  Every policy observes the same cache limit and all
arrivals remain in the JSS denominator.

In addition to JSS, we report P95 TTFT and P99 of each request's maximum TPOT
to expose tail behavior.  Cache sweeps report rejection and peak reserved-cache
utilization;
mobility sweeps report mobile-session success and successful transfers among
attempts.  Confidence intervals are computed across seed-level aggregates,
not across individual requests, so one long trace does not masquerade as 400
independent replications.  We make descriptive comparisons and do not attach
significance labels to small differences whose intervals may overlap.

Before the reported sweeps, seven unit tests check cache-infeasible rejection,
reservation release, deadline lookahead, bounded runtime growth, reactive
growth, causal migration, and resource-preserving heterogeneity scaling.  A
separate smoke trace produces 400 policy--request records and 113 handover
records, and validates record counts, capacity accounting, and outcome fields.
These checks target simulator invariants; they are not a substitute for the
hardware calibration discussed below.

\begin{figure*}[t]
\centering
\includegraphics[width=0.98\textwidth]{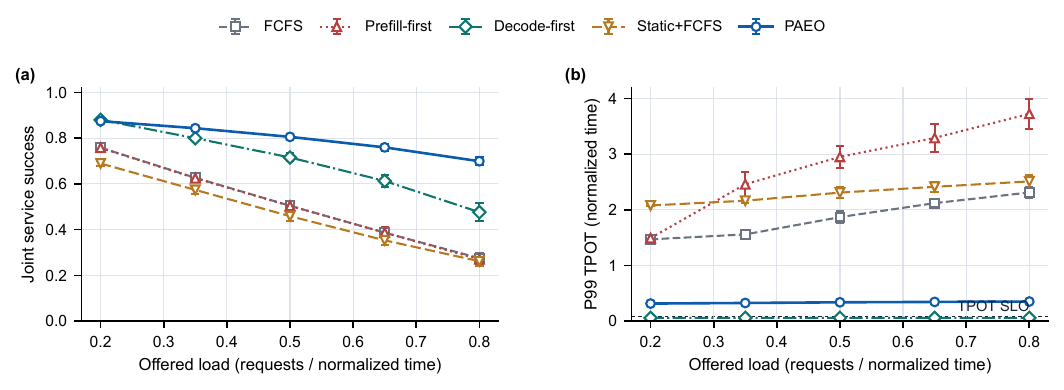}
\caption{Load trade-off over 20 seeds (mean and 95\% CI).  (a) Joint service
success counts all arrivals.  (b) P99 maximum TPOT; the dashed line is the
TPOT SLO.  \method{} increasingly improves joint success under contention,
whereas decode-first preserves the lowest TPOT.}
\label{fig:load}
\end{figure*}

\subsection{Load and Phase Trade-off}
Fig.~\ref{fig:load} shows that no policy dominates every latency dimension.
At load 0.20, decode-first narrowly leads \method{} in JSS (88.0\% versus
87.4\%).  At loads 0.35, 0.50, 0.65, and 0.80, \method{} reaches 84.4\%,
80.6\%, 76.0\%, and 69.9\%, compared with 80.0\%, 71.6\%, 61.3\%, and
47.6\% for decode-first.  Thus the high-load gain is 22.3 percentage points.
At load 0.80, static+FCFS, dynamic FCFS, and prefill-first reach only 26.2\%,
27.5\%, and 27.0\% JSS; dynamic placement alone closes just 3.0\% of the
static+FCFS-to-\method{} gap.  For prefill-first, dynamic FCFS, \method{}, and
decode-first, P95 TTFT is 2.00, 2.04, 2.45, and 9.89, while P99 maximum TPOT
is 3.72, 2.31, 0.352, and 0.059, respectively.  Thus placement alone is
insufficient: decode-first protects active tokens, FCFS-like policies protect
first tokens, and \method{} improves JSS by balancing both tails.

\begin{figure*}[t]
\centering
\includegraphics[width=0.98\textwidth]{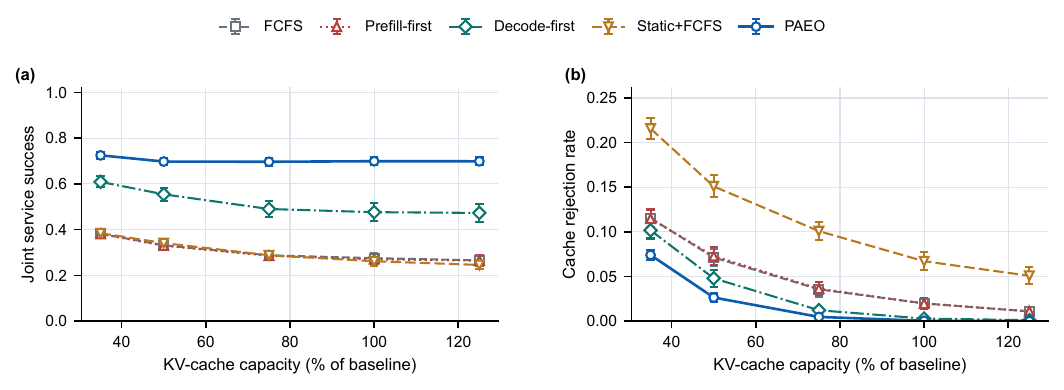}
\caption{Finite-cache behavior at load 0.80 over 20 seeds (mean and 95\% CI).
(a) Joint service success.  (b) Cache-rejection fraction.  More cache reduces
rejection, but can admit extra compute work; success therefore need not vary
monotonically with capacity.}
\label{fig:cache}
\end{figure*}

\subsection{Finite Cache and Heterogeneous Nodes}
Fig.~\ref{fig:cache} varies both node capacities from 35\% to 125\% of the
baseline.  \method{} keeps JSS near 70\% across the range while its
cache-rejection rate falls as capacity grows.  Importantly, additional cache
does not guarantee monotonically higher success: admitting more resident work
can shift the bottleneck from memory to compute.  This is why JSS, rather than
admitted-only SLO attainment, is the primary metric.
At 35\% capacity, \method{} rejects 7.4\% of arrivals and reaches 72.5\% JSS;
at baseline capacity, rejection falls to 0.04\% while JSS is 69.9\%.  The
tight and baseline settings reach mean peak reserved-cache utilizations of
99.7\% and 90.7\%, confirming that tight cache nearly saturates reservations.
The tighter system filters some work but still charges every rejection, showing
that reduced compute contention can offset part of the rejection cost.
Decode-first exhibits the bottleneck shift more strongly, falling from 60.9\%
to 47.6\% JSS as capacity increases from 35\% to baseline.  This is not an
argument for less memory; cache expansion without compute or admission control
can move, rather than remove, the limiting resource.

\input{tables/heterogeneity.tex}

Table~\ref{tab:heterogeneity} scales the difference between nodes while
preserving mean speed, total cache, and mean access delay.  Across all four
tested levels, \method{} exceeds decode-first by 13.3--22.8 points and
static+FCFS by 33.9--43.7 points.  The trend is nonmonotonic, so the evidence
supports robustness over this tested range rather than improvement with
heterogeneity itself.

\begin{figure*}[t]
\centering
\includegraphics[width=0.92\textwidth]{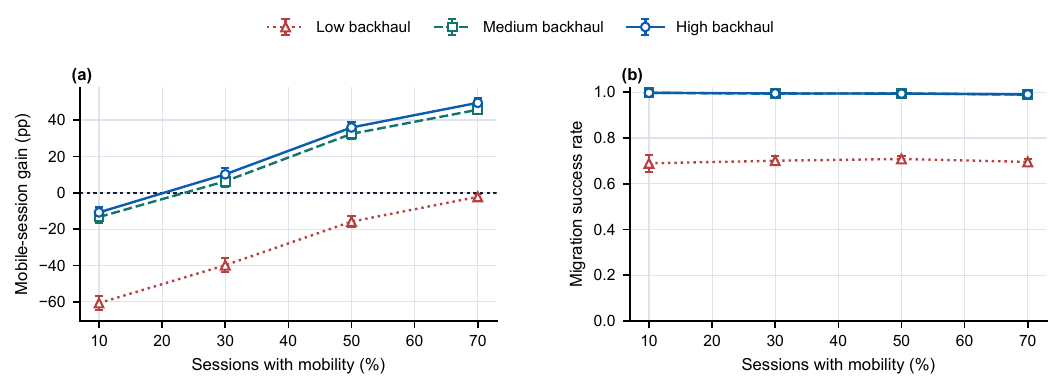}
\caption{Mobility/backhaul trade-off at load 0.80 over 20 paired seeds (mean
and 95\% CI).  (a) \method{} minus decode-first mobile-session success.
(b) Successful migrations among attempts.  Migration helps only when transfer
is sufficiently feasible and mobility creates enough remote-service cost.}
\label{fig:mobility}
\end{figure*}

\subsection{Mobility and Backhaul}
Fig.~\ref{fig:mobility} exposes a feasibility boundary.  At bandwidth 3000,
migration succeeds for about 99\% of attempts and \method{} changes from a
$-13.4$-point mobile-session disadvantage at 10\% mobility to gains of 6.3,
32.4, and 45.7 points at 30\%, 50\%, and 70\% mobility.  Bandwidth 6000 shows
a similar transition.  At bandwidth 1000, migration succeeds in only about
69--71\% of attempts and \method{} remains behind decode-first throughout the
sweep.  These results reject a blanket ``always migrate'' claim: phase-aware
orchestration pays off only when transfer and accumulated remote delay justify
moving the state.
The low-mobility disadvantage is also informative.  When 10\% of sessions
move, decode-first benefits the larger stationary population through strict
token priority, while \method{} also advances prefills.  As mobility grows,
remote penalties affect more sessions and feasible migration becomes valuable
enough to reverse the comparison.  The crossover therefore depends jointly
on mobility and backhaul; quoting only the 70\% endpoint would conceal the
region in which the proposed policy should not be selected.

\begin{figure*}[t]
\centering
\includegraphics[width=0.92\textwidth]{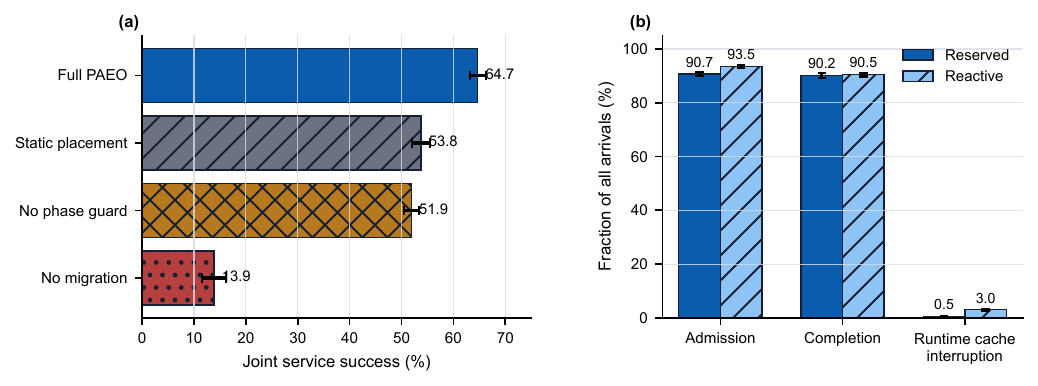}
\caption{Component ablation at load 0.80, mobility 0.50, and bandwidth 3000
over 20 paired seeds (mean and 95\% CI).  (a) Removing migration, phase guard,
or dynamic placement.  (b) Under 35\% cache, reservation trades lower
admission for fewer runtime cache interruptions; the joint-success difference
between reserved and reactive variants is negligible.}
\label{fig:ablation}
\end{figure*}

\subsection{Ablation and Limitations}
Fig.~\ref{fig:ablation}(a) attributes the stressed-setting result.  Full
\method{} obtains 64.7\% JSS, compared with 53.8\% for static placement,
51.9\% without the phase guard, and 13.9\% without migration.  Removing the
guard also raises P99 maximum TPOT from 0.361 to 2.846, directly connecting
deadline protection to the phase-interference claim.  Under 35\% cache,
Fig.~\ref{fig:ablation}(b) shows the intended reliability--utilization
trade-off: reservation admits 90.7\% rather than 93.5\%, but reduces runtime
cache interruptions from 3.0\% to 0.5\%.  Their JSS values, 63.6\% and 63.5\%,
are effectively equal; reservation provides predictable capacity rather than
a universal success gain.

\subsection{Policy-Selection Implications}
The experiments imply conditional operating rules.  Decode-first suits light
load and contracts dominated by active-session token latency; under contention,
guarded prefill improves JSS but not TPOT.  Cache reservation converts uncertain
runtime failures into admission decisions, whereas reactive growth is useful
when interruption is acceptable.  Migration should first pass a transfer-
feasibility test, and the nonmonotonic heterogeneity sweep calls for evaluating
the deployed node profile rather than assuming that heterogeneity is beneficial.

The normalized study does not model GPU kernels, continuous batching, wireless
channel variation, or a particular LLM/hardware pair; it also fixes the output
estimator and uses two nodes.  It therefore establishes mechanisms and
conditional trade-offs, not production speedups.  Next steps are calibrated
batched-kernel profiles, larger topologies, estimator-error sweeps, and
time-varying radio/backhaul traces.  Estimator underprediction raises cache-
expansion risk, whereas overprediction reduces admission.

\section{Conclusion}
This paper presented \method{}, an online policy that coordinates generative
AI prefill and decode with finite cache, heterogeneous wireless-edge nodes,
and mobility.  Cache-reserved admission and placement expose memory pressure;
a deadline guard uses prefill gaps without abandoning active decode; and a
transfer/backlog test prevents unconditional state migration.  Simulations
show higher all-arrival joint SLO success under contention and feasible
mobility, while also revealing lower-load, TPOT, cache-utilization, and
backhaul trade-offs.  The next step is hardware-calibrated validation rather
than a broader optimality claim.

\bibliographystyle{IEEEtran}
\bibliography{references}

\end{document}

%% file: tables/heterogeneity.tex
\begin{table}[t]
\caption{Robustness to edge-node heterogeneity at load 0.80 (mean $\pm$ 95\% confidence half-width; 20 paired seeds). DF: decode-first; SF: static+FCFS.}
\label{tab:heterogeneity}
\centering
\footnotesize
\setlength{\tabcolsep}{2.8pt}
\begin{tabular}{c c c c}
\hline
Heterogeneity $h$ & PAEO (\%) & Gain vs. DF (pp) & Gain vs. SF (pp) \\
\hline
0.0 & $65.2 \pm 1.2$ & $22.8 \pm 3.3$ & $42.9 \pm 1.7$ \\
0.5 & $64.2 \pm 1.4$ & $15.8 \pm 2.8$ & $38.4 \pm 1.3$ \\
1.0 & $69.9 \pm 1.7$ & $22.3 \pm 2.9$ & $43.7 \pm 1.3$ \\
1.5 & $60.0 \pm 1.6$ & $13.3 \pm 3.0$ & $33.9 \pm 1.5$ \\
\hline
\end{tabular}
\end{table}

%% file: references.bib
@inproceedings{chen2024optimizing,
  title={Optimizing NOMA transmissions to advance federated learning in vehicular networks},
  author={Chen, Ziru and Ni, Zhou and Guan, Peiyuan and Wang, Lu and Cai, Lin X and Hashemi, Morteza and Li, Zongzhi},
  booktitle={GLOBECOM 2024-2024 IEEE Global Communications Conference},
  pages={962--967},
  year={2024},
  organization={IEEE}
}

@inproceedings{chen2025hierarchical,
  title={Hierarchical Reinforcement Learning for Next Generation of Multi-AP Coordinated Spatial Reuse},
  author={Chen, Ziru and Talarico, Salvatore and Xia, Qing and Peng, Xihan and Hao, Xing and Cai, Lin X},
  booktitle={GLOBECOM 2025-2025 IEEE Global Communications Conference},
  pages={1390--1395},
  year={2025},
  organization={IEEE}
}

@inproceedings{chen2025cost,
  title={Cost optimization for serverless edge computing with budget constraints using deep reinforcement learning},
  author={Chen, Chen and Guan, Peiyuan and Chen, Ziru and Taherkordi, Amir and Hou, Fen and Cai, Lin X},
  booktitle={ICC 2025-IEEE International Conference on Communications},
  pages={5718--5723},
  year={2025},
  organization={IEEE}
}

@inproceedings{guan2024context,
  title={Context-aware container orchestration in serverless edge computing},
  author={Guan, Peiyuan and Chen, Chen and Chen, Ziru and Cai, Lin X and Hao, Xing and Taherkordi, Amir},
  booktitle={GLOBECOM 2024-2024 IEEE Global Communications Conference},
  pages={1041--1046},
  year={2024},
  organization={IEEE}
}

@article{zhang2024mobile,
  title={Mobile edge deployment and resource management for maritime wireless networks},
  author={Zhang, Chaoyue and Lin, Bin and Chen, Ziru and Cai, Lin X and Duan, Jianli},
  journal={IEEE Transactions on Vehicular Technology},
  volume={74},
  number={5},
  pages={7928--7939},
  year={2024},
  publisher={IEEE}
}

@article{mao2017mec,
  author  = {Yuyi Mao and Changsheng You and Jun Zhang and Kaibin Huang and Khaled B. Letaief},
  title   = {A Survey on Mobile Edge Computing: The Communication Perspective},
  journal = {IEEE Communications Surveys \& Tutorials},
  volume  = {19},
  number  = {4},
  pages   = {2322--2358},
  year    = {2017},
  doi     = {10.1109/COMST.2017.2745201}
}

@inproceedings{yu2022orca,
  author    = {Gyeong-In Yu and Joo Seong Jeong and Geon-Woo Kim and Soojeong Kim and Byung-Gon Chun},
  title     = {Orca: A Distributed Serving System for Transformer-Based Generative Models},
  booktitle = {16th USENIX Symposium on Operating Systems Design and Implementation (OSDI 22)},
  pages     = {521--538},
  year      = {2022},
  publisher = {USENIX Association}
}

@inproceedings{kwon2023vllm,
  author    = {Woosuk Kwon and Zhuohan Li and Siyuan Zhuang and Ying Sheng and Lianmin Zheng and Cody Hao Yu and Joseph E. Gonzalez and Hao Zhang and Ion Stoica},
  title     = {Efficient Memory Management for Large Language Model Serving with {PagedAttention}},
  booktitle = {Proceedings of the 29th Symposium on Operating Systems Principles},
  pages     = {611--626},
  year      = {2023},
  doi       = {10.1145/3600006.3613165}
}

@inproceedings{patel2024splitwise,
  author    = {Pratyush Patel and Esha Choukse and Chaojie Zhang and Aashaka Shah and {\'{I}}{\~n}igo Goiri and Saeed Maleki and Ricardo Bianchini},
  title     = {Splitwise: Efficient Generative {LLM} Inference Using Phase Splitting},
  booktitle = {2024 ACM/IEEE 51st Annual International Symposium on Computer Architecture (ISCA)},
  pages     = {118--132},
  year      = {2024},
  doi       = {10.1109/ISCA59077.2024.00019}
}

@inproceedings{agrawal2024sarathi,
  author    = {Amey Agrawal and Nitin Kedia and Ashish Panwar and Jayashree Mohan and Nipun Kwatra and Bhargav Gulavani and Alexey Tumanov and Ramachandran Ramjee},
  title     = {Taming Throughput-Latency Tradeoff in {LLM} Inference with {Sarathi-Serve}},
  booktitle = {18th USENIX Symposium on Operating Systems Design and Implementation (OSDI 24)},
  pages     = {117--134},
  year      = {2024},
  publisher = {USENIX Association}
}

@inproceedings{sun2024llumnix,
  author    = {Biao Sun and Ziming Huang and Hanyu Zhao and Wencong Xiao and Xinyi Zhang and Yong Li and Wei Lin},
  title     = {Llumnix: Dynamic Scheduling for Large Language Model Serving},
  booktitle = {18th USENIX Symposium on Operating Systems Design and Implementation (OSDI 24)},
  pages     = {173--191},
  year      = {2024},
  publisher = {USENIX Association}
}

@inproceedings{zhong2024distserve,
  author    = {Yinmin Zhong and Shengyu Liu and Junda Chen and Jianbo Hu and Yibo Zhu and Xuanzhe Liu and Xin Jin and Hao Zhang},
  title     = {DistServe: Disaggregating Prefill and Decoding for Goodput-Optimized Large Language Model Serving},
  booktitle = {18th USENIX Symposium on Operating Systems Design and Implementation (OSDI 24)},
  pages     = {193--210},
  year      = {2024},
  publisher = {USENIX Association}
}

@inproceedings{zhu2025wireless,
  author    = {Bingjie Zhu and Zhixiong Chen and Liqiang Zhao and Hyundong Shin and Arumugam Nallanathan},
  title     = {Joint Caching and Inference for Large Language Models in Wireless Networks},
  booktitle = {2025 IEEE International Conference on Communications (ICC)},
  pages     = {6285--6290},
  year      = {2025},
  doi       = {10.1109/ICC52391.2025.11161094}
}

@inproceedings{xu2025mobileedge,
  author    = {Minrui Xu and Dusit Niyato and Christopher G. Brinton},
  title     = {Serving Long-Context {LLMs} at the Mobile Edge: Test-Time Reinforcement Learning-Based Model Caching and Inference Offloading},
  booktitle = {2025 IEEE Global Communications Conference (GLOBECOM)},
  pages     = {3873--3878},
  year      = {2025},
  doi       = {10.1109/GLOBECOM59602.2025.11432543}
}

@article{lee2026handover,
  author  = {Seunghun Lee and Jihong Park and Ce Zheng and Hyuncheol Park},
  title   = {Low-Latency Edge {LLM} Handover via Joint {KV} Cache Transfer and Token Prefill},
  journal = {arXiv preprint arXiv:2603.28018},
  year    = {2026}
}
